# Spin–orbit-induced magnetism and crystal-symmetry design of anomalous Hall effect in altermagnets

Jiahao Shentu[1], Jianting Dong[1], Yizhuo Song[1], Qing Zhang[1], Chen Wang[1], and Jia Zhang[1*]

[1]*School of Physics and Wuhan National High Magnetic Field Center, Huazhong University of Science and Technology, 430074 Wuhan, China.*

[*]jiazhang@hust.edu.cn

## Abstract

The anomalous Hall effect (AHE) serves as a versatile electrical probe of magnetic order parameters in magnets, governed by the interplay between spin–orbit coupling (SOC) and magnetic order. In altermagnets, a finite magnetic moment and anomalous Hall conductivity (AHC) are in principle symmetry-allowed. However, unlike ferromagnets, the AHE in altermagnets depends on two magnetic order parameters: the Néel vector and the SOC-induced net magnetic moment. Moreover, the AHC is symmetry-forced to vanish in the magnetic ground state of most experimentally discovered altermagnets, which has hindered deployment of the AHE as an efficient electrical probe of antiferromagnetic order. In this work, we first examine the type of SOC induced net magnetic moment and then develop a unified theoretical framework for the AHC in altermagnets and identify leading-order contributions for 10 spin Laue groups based on group representation and spin-group theory. We benchmark this framework on the *g*-wave altermagnet CrSb, whose bulk ground state hosts a vanishing AHC whereas thin films can exhibit a substantial AHC. Remarkably, CrSb ($1\bar{1}00$) thin films with nonrelativistic spin-degenerate bands display an intrinsic AHC reaching hundreds of S/cm at the Fermi level, with the dependence of AHC on antiferromagnetic order parameters verified by first-principles calculations. Our work elucidates the symmetry principles and crystal-symmetry engineering of the AHE in altermagnets, laying the foundation for next-generation antiferromagnetic spintronic devices.

*Introduction*—The anomalous Hall effect (AHE) serves as an electrical probe for characterizing the magnetic order and topological band properties of materials[1-5] and forms the theoretical underpinning of magnetic storage, magnetic sensing, and low-power spintronic devices. Its microscopic mechanisms include the intrinsic Berry curvature[6], skew scattering[7], and side jump[1,8]. Although historically associated with ferromagnets, the AHE does not require a net magnetic moment. In conventional spin-degenerate collinear AFMs, magnetic sublattices are connected by fractional translation with $T\tau$ symmetry or by spatial inversion with $PT$ symmetry that forbid the existence of AHE. However, a sizable AHE in noncollinear antiferromagnets, including $Mn_3Ir$[9] and $Mn_3Sn$[10], followed by its experimental observation[11], established that a Hall response can be controlled by antiferromagnetic order even when the net magnetization is vanishingly small.

The discovery of altermagnets[12,13], has extended AHE to collinear antiferromagnetic order. In these systems, different magnetic sublattices are connected by rotational operations (proper or improper), which lifts the global spin degeneracy and gives rise to nonrelativistic spin splitting in momentum space. AHE has been predicted or reported in several materials, including $RuO_2$, CrSb, $\alpha$-$Fe_2O_3$, $\alpha$-MnTe and FeS[14-19]. Nevertheless, nonrelativistic spin splitting and a finite AHC have different physical origins and obey different symmetry restrictions. In particular, a spin-split band structure does not guarantee a Hall response for a given Néel vector orientation, indicating there is no inherent causal link between altermagnetic order and the emergence of the AHE[20-22].

In altermagnets, an additional magnetic order parameter needs to be taken into account when a small net moment is induced by SOC. Although symmetry classifications of Hall responses based only on the Néel vector provide complementary information[23], the Néel-vector and the induced magnetic moment have different perturbative orders. The Néel vector remains finite as SOC vanishes, whereas a net moment requires SOC. Treating their Hall coefficients without counting the moment can therefore obscure which mechanism contributes at leading order. This issue is relevant to the relation between altermagnetism and SOC induced weak ferromagnetism[22], and to the interpretation of a Hall signal as a probe of compensated order.

In this work, we first examine the SOC hierarchy of the induced net moment and then construct symmetry-allowed expansions of the anomalous Hall conductivity (AHC) in the Néel vector and the net moment for the 10 altermagnetic spin Laue groups. We then use CrSb films to connect this framework to a concrete transport response. We subsequently perform quantitative first-principles calculations on CrSb ($1\bar{1}00$) film. The magnetic order dependence and SOC scaling of the AHC corroborate our theoretical analysis. Remarkably, the AHC of the CrSb ($1\bar{1}00$) thin film may exceed several hundreds of S/cm, a large value that is quite rare in AFMs. Our work clarifies the mechanism of the AHE in collinear AFMs and provides valuable guidance for antiferromagnetic spintronic devices.

*Spin–orbit hierarchy of magnetic energy and induced magnetic moment*—We consider altermagnets with two magnetic sublattices A and B, with moments $\boldsymbol{m_A}$ and $\boldsymbol{m_B}$. We define the Néel vector $\boldsymbol{n} = \boldsymbol{m_A} - \boldsymbol{m_B}$ and the net moment $\boldsymbol{m} = \boldsymbol{m_A} + \boldsymbol{m_B}$. Owing to the strong AFM exchange coupling, the Néel vector $\boldsymbol{n}$ already exists in the nonrelativistic limit. By contrast, the net magnetic moment $\boldsymbol{m}$ is induced by the Dzyaloshinskii–Moriya interaction (DMI)[26,27], the magnetic anisotropy energy (MAE), or higher-order exchange interactions only when SOC is included. Below, by analyzing the $\boldsymbol{m}$–$\boldsymbol{n}$ coupling terms in magnetic energy $\varepsilon(\boldsymbol{n}, \boldsymbol{m})$, we determine the lowest SOC order of the induced moment before analyzing its contribution to the AHC.

Accordingly, when SOC is included, vectors in real and spin spaces are coupled via the SOC Hamiltonian, which reads

$$\hat{H}_{SOC} = \lambda O_i^j \hat{L}_i \hat{\sigma}_j \tag{1}$$

where $\lambda$, $\hat{L}$, $\hat{\sigma}$ denote the SOC strength, the effective orbital angular momentum operator, and the spin operator, respectively. The spin-orbit vectors $O_i^j$ specify the relative orientation of the spin and lattice frames[24,25]. Thus, identifying the SOC order of each energy term reduces to determining the minimum number of SOC insertions required for that term. To identify the source of the induced net moment $\boldsymbol{m}$, consider the bilinear coupling energy:

$$\varepsilon_{\text{couple}} = \boldsymbol{m}^{\mathrm{T}} \boldsymbol{K} \boldsymbol{n} \tag{2}$$

with

$$\boldsymbol{K} = \frac{\mathrm{tr}\boldsymbol{K}}{3} \boldsymbol{I} + \frac{\boldsymbol{K} - \boldsymbol{K}^{T}}{2} + \left( \frac{\boldsymbol{K} + \boldsymbol{K}^{T}}{2} - \frac{\mathrm{tr}\boldsymbol{K}}{3} \boldsymbol{I} \right) \tag{3}$$

The three terms in Eq. (3) correspond to a scalar term $\boldsymbol{m} \cdot \boldsymbol{n}$, a vector term $\boldsymbol{m} \times \boldsymbol{n}$, and a symmetric traceless tensor, respectively. In principle, the scalar term can be of zeroth order in SOC, but it is forbidden in all 10 altermagnetic spin Laue groups owing to the sublattice-interchanging symmetry operations. The antisymmetric part corresponds to the DMI:

$$\boldsymbol{D} \cdot \left( \boldsymbol{m}_A \times \boldsymbol{m}_B \right) = \frac{1}{2} \boldsymbol{D} \cdot \left( \boldsymbol{n} \times \boldsymbol{m} \right) \tag{4}$$

which can appear at first order in SOC[26-28]. The symmetric part originates from MAE:

$$\boldsymbol{m}_A^T \mathcal{A}_A \boldsymbol{m}_A + \boldsymbol{m}_B^T \mathcal{A}_B \boldsymbol{m}_B = \frac{1}{4} \left[ \boldsymbol{m}^T \left( \mathcal{A}_A + \mathcal{A}_B \right) \boldsymbol{m} + \boldsymbol{n}^T \left( \mathcal{A}_A + \mathcal{A}_B \right) \boldsymbol{n} + 2 \boldsymbol{m}^T \left( \mathcal{A}_A - \mathcal{A}_B \right) \boldsymbol{n} \right] \tag{5}$$

and is therefore at least second order in SOC[22,29-31]. The symmetric anisotropic exchange $\boldsymbol{m}_A^T \Gamma \boldsymbol{m}_B = \frac{1}{4} \left[ \boldsymbol{m}^T \Gamma \boldsymbol{m} - \boldsymbol{n}^T \Gamma \boldsymbol{n} \right]$, makes no contribution to the $\boldsymbol{m}$–$\boldsymbol{n}$ cross energy terms.

On this basis, we systematically analyze the $\boldsymbol{m}$–$\boldsymbol{n}$ coupling terms in the magnetic energy for all altermagnetic spin Laue groups as summarized in Table 1. DMI-type coupling permits a net moment at first order in SOC, whereas symmetric MAE-type coupling can emerge only at second order in SOC. If the bilinear coupling is forbidden, the leading net magnetic moment $\boldsymbol{m}$ must instead be determined from higher-order invariants and is therefore at least third order in SOC. These SOC orders of the induced moment enter the AHC expansion discussed below.

*AHC expansion in the Néel vector $\boldsymbol{n}$ and net moment $\boldsymbol{m}$ for altermagnets*—We now use these two order parameters to expand the AHC. The AHC corresponds to the antisymmetric part of the conductivity tensor, whose three independent components define a pseudovector $\boldsymbol{h}$ satisfying the relation $h_i = -\frac{1}{2}\varepsilon_{ijk}\sigma_{jk}^{\mathrm{H}}$. The AHC vector $\boldsymbol{h}$ is a function of the Néel vector $\boldsymbol{n}$ and net moment $\boldsymbol{m}$ defined above, and can be expanded in increasing powers of these variables. Under time reversal ($T$), $\boldsymbol{n}$, $\boldsymbol{m}$ and $\boldsymbol{h}$ all change sign. However, under the permutation of the two sublattices, Néel vector $\boldsymbol{n}$ changes sign while $\boldsymbol{m}$ remains invariant. This sublattice permutation must therefore be retained when the expansion is constructed from the nonmagnetic point group.

In what follows, we first take the two-dimensional (2D) CrSb ($1\bar{1}00$) thin film as a concrete example to illustrate the group representation analysis. Fig. 1. (a) and (d) depict the crystal structures of bulk CrSb and the CrSb ($1\bar{1}00$) film, respectively. The CrSb ($1\bar{1}00$) film belongs to the nonmagnetic point group *mm2*, which has four symmetry operations: the identity operation E, a twofold rotation about the $z$ axis $\mathrm{C_{2z}}$, and mirror reflections $\mathrm{M_x}$ and $\mathrm{M_y}$ in the planes perpendicular to the $x$ and $y$ axes, respectively. The symmetry operations $\mathrm{C_{2z}}$ and $\mathrm{M_y}$ interchange the two magnetic sublattices. Consequently, $m_x$, $m_y$, and $m_z$ belong to the $\mathrm{B_2}$, $\mathrm{B_1}$, and $\mathrm{A_2}$ irreducible representations, respectively, while $n_x$, $n_y$, and $n_z$ belong to the $\mathrm{A_1}$, $\mathrm{A_2}$, and $\mathrm{B_1}$ irreducible representations.

For in-plane transport, we focus on the AHC component $\sigma_{xy} = -h_z$, which transforms as the $\mathrm{A_2}$ representation. The allowed linear contribution is

$$\sigma_{xy}^{(1)} = a_1 n_y + a_2 m_z \tag{6}$$

where $a_1$ and $a_2$ are expansion coefficients. For expansions at third or higher order in $\boldsymbol{n}$ and $\boldsymbol{m}$, the group-representation analysis described above becomes cumbersome. An equivalent tensor transformation method is detailed in **Supplementary Note 1**.

For collinear AFMs, the sublattice-permutation information described above is inherently encoded in the nontrivial spin point-group operations $\{U \| R\}$, where $U$ and $R$ are the transformation matrices acting on spin space and real space, respectively. For example, the generators of the nontrivial spin group of the CrSb ($1\bar{1}00$) film can be chosen as $\{T \| C_{2z}\}$ and $\{E \| M_x\}$, such that $C_{2z}$ interchanges the magnetic sublattices while $M_x$ leaves them invariant. Since the pseudovector $\boldsymbol{h}$ is invariant under spatial inversion $P$, the form of the above expansion is uniquely determined for each spin Laue group.

Table 1 also summarizes the linear expansions for the 10 altermagnetic spin Laue groups. The AHC expressions for spin Laue groups ${}^{1}4/{}^{1}m^{-1}m^{-1}m$, ${}^{1}{-3}^{-1}m$ and ${}^{1}6/{}^{1}m^{-1}m^{-1}m$ are identical. Their distinctions emerge only when the expansion is carried out to the third order in the magnetic variables, as detailed in **Supplementary Note 2**. Furthermore, the Hall vector has the form $\boldsymbol{h}=a_1(-n_y, n_x, 0)$ and is strictly perpendicular to $\boldsymbol{n}$ at this order. The associated phenomenon has been experimentally verified and termed the in-plane AHE[15,23]. This behavior differs markedly from that of conventional ferromagnets, in which $\boldsymbol{h}$ is generally proportional to $\boldsymbol{m}$, indicating that the AHC in altermagnets is dominated by $\boldsymbol{n}$ rather than $\boldsymbol{m}$. Therefore, the AHC-$\boldsymbol{H}$ and $\boldsymbol{m}$-$\boldsymbol{H}$ loops are distinct and probe the orientations of the Néel vector and the net magnetic moment, respectively[15,23]. For spin Laue groups ${}^{-1}6/{}^{-1}m$, ${}^{-1}6/{}^{-1}m^{-1}m^{1}m$ and ${}^{1}m^{1}{-3}^{-1}m$, all first-order contributions from $\boldsymbol{n}$ vanish, leaving only the $\boldsymbol{m}$-dependent contribution. As for the $\boldsymbol{m}$-dependent contribution, a term linear in $\boldsymbol{m}$ is symmetry-allowed in every group because $\boldsymbol{h}$ and $\boldsymbol{m}$ are both $T$-odd pseudovectors. Symmetry permits these terms but does not fix their magnitudes.

The SOC order of the prefactors of the Néel vector $\boldsymbol{n}$ is rigorously determined by the SOC expansion based on spin-group. The detailed derivations are provided in **Supplementary Note 3**. The resulting expansion of $\sigma_{xy}$ in terms of the Néel vector $\boldsymbol{n}$ is fully consistent with the results obtained from the group representation analysis in the main text.

In the linear expansion, $\boldsymbol{h}$ lives in real space while $\boldsymbol{m}$ and $\boldsymbol{n}$ live in spin space, so at least one SOC insertion is required to map the spin direction onto the lattice direction. The linear Hall coefficients therefore start at first or higher order in SOC. Using the SOC orders of the induced moment derived above, we truncate the linear expansion at second order in SOC (last column of Table 1). The CrSb ($1\bar{1}00$) thin film analyzed using the above group-representation expansion belongs to the ${}^{1}m^{-1}m^{-1}m$ spin Laue group. the $h_z$ entry in Table 1 gives the same allowed terms as Eq. (6), with $\sigma_{xy} = -h_z$. The CrSb $(11\bar{2}0)$ film discussed below belongs to the ${}^{1}m^{-1}m^{-1}m$ as well but a coordinate permutation ($x \rightarrow -z$, $y \rightarrow -x$, $z \rightarrow y$) is required for comparison with that in Table 1.

Table 1 Bilinear magnetic energy and linear anomalous Hall response of altermagnets, classified by spin Laue group. The coupling type is followed by the lowest SOC order of the induced moment $\boldsymbol{m}$. The superscripts 1 and −1 label spin sublattice-preserving and sublattice-interchanging operations, respectively. The listed generators are supplemented by the sublattice-preserving inversion ${}^{1}\mathrm{P}$.

| Spin Laue group<br>Generators | Candidate | $\boldsymbol{m}$–$\boldsymbol{n}$ coupling energy (up to second order in SOC) | Type and order of SOC-induced $\boldsymbol{m}$ | Hall vector linear in $\boldsymbol{n}$ and $\boldsymbol{m}$ | Hall vector up to second order in SOC |
| --- | --- | --- | --- | --- | --- |
| ${}^{1}4/{}^{1}m^{-1}m^{-1}m$<br>${}^{1}C_{4z}$, ${}^{-1}C_{2x}$ | $KMnF_3$ | $bm_xn_y - bm_yn_x$ | DMI<br>1 | $h_x = -a_1n_y + a_2m_x$<br>$h_y = a_1n_x + a_2m_y$<br>$h_z = a_3m_z$ | $h_x = -a_1n_y + a_2m_x$<br>$h_y = a_1n_x + a_2m_y$<br>$h_z = 0$ |
| ${}^{1}{-3}^{-1}m$<br>${}^{1}C_{3z}$, ${}^{-1}C_{2x}$ | $\alpha$-$Fe_2O_3$ | $bm_xn_y - bm_yn_x$ | DMI<br>1 | $h_x = -a_1n_y + a_2m_x$<br>$h_y = a_1n_x + a_2m_y$<br>$h_z = a_3m_z$ | $h_x = -a_1n_y + a_2m_x$<br>$h_y = a_1n_x + a_2m_y$<br>$h_z = 0$ |
| ${}^{1}6/{}^{1}m^{-1}m^{-1}m$<br>${}^{1}C_{6z}$, ${}^{-1}C_{2x}$ | – | $bm_xn_y - bm_yn_x$ | DMI<br>1 | $h_x = -a_1n_y + a_2m_x$<br>$h_y = a_1n_x + a_2m_y$<br>$h_z = a_3m_z$ | $h_x = -a_1n_y + a_2m_x$<br>$h_y = a_1n_x + a_2m_y$<br>$h_z = 0$ |
| ${}^{-1}6/{}^{-1}m$<br>${}^{-1}C_{6z}$ | – | 0 | Higher order<br>3 | $h_x = a_1m_x - a_2m_y$<br>$h_y = a_1m_y + a_2m_x$<br>$h_z = a_3m_z$ | $h_x = 0$<br>$h_y = 0$<br>$h_z = 0$ |
| ${}^{-1}6/{}^{-1}m^{-1}m^{1}m$<br>${}^{-1}C_{6z}$, ${}^{-1}C_{2x}$ | CrSb<br>MnTe | 0 | Higher order<br>3 | $h_x = a_1m_x$<br>$h_y = a_1m_y$<br>$h_z = a_2m_z$ | $h_x = 0$<br>$h_y = 0$<br>$h_z = 0$ |
| ${}^{1}m^{1}{-3}^{-1}m$<br>${}^{-1}C_{4z}$, ${}^{1}C_{3[111]}$ | – | 0 | Higher order<br>3 | $h_x = a_1m_x$<br>$h_y = a_1m_y$<br>$h_z = a_1m_z$ | $h_x = 0$<br>$h_y = 0$<br>$h_z = 0$ |
| ${}^{1}m^{-1}m^{-1}m$<br>${}^{-1}C_{2z}$, ${}^{-1}C_{2y}$ | CrSb$(1\bar{1}00)$<br>CrSb$(11\bar{2}0)$<br>$La_2CuO_4$ | $b_1m_yn_z + b_2m_zn_y$ | DMI and MAE<br>1 | $h_x = a_1m_x$<br>$h_y = a_2n_z + a_3m_y$<br>$h_z = a_4n_y + a_5m_z$ | $h_x = 0$<br>$h_y = a_2n_z + a_3m_y$<br>$h_z = a_4n_y + a_5m_z$ |
| ${}^{-1}2/{}^{-1}m$<br>${}^{-1}C_{2z}$ | $CuF_2$ | $b_1m_xn_z + b_2m_yn_z$<br>$+ b_3m_zn_x + b_4m_zn_y$ | DMI and MAE<br>1 | $h_x = a_1n_z + a_2m_x + a_3m_y$<br>$h_y = a_4n_z + a_5m_x + a_6m_y$<br>$h_z = a_7n_x + a_8n_y + a_9m_z$ | $h_x = a_1n_z + a_2m_x + a_3m_y$<br>$h_y = a_4n_z + a_5m_x + a_6m_y$<br>$h_z = a_7n_x + a_8n_y + a_9m_z$ |

| Spin Laue group Generators | Candidate | ***m–n* coupling energy (up to second order in SOC)** | Type and order of SOC-induced ***m*** | Hall vector linear in ***n*** and ***m*** | Hall vector up to second order in SOC |
|---|---|---|---|---|---|
| ${}^{-1}4/{}^{1}m{}^{-1}m{}^{1}m$<br>${}^{-1}C_{4z}$, ${}^{-1}C_{2x}$ | $RuO_2$<br>$MnF_2$ | $bm_xn_y + bm_yn_x$ | MAE<br>2 | $h_x = a_1n_y + a_2m_x$<br>$h_y = a_1n_x + a_2m_y$<br>$h_z = a_3m_z$ | $h_x = a_1n_y$<br>$h_y = a_1n_x$<br>$h_z = 0$ |
| ${}^{-1}4/{}^{1}m$<br>${}^{-1}C_{4z}$ | $KRu_4O_8$ | $b_1m_yn_y - b_1m_xn_x$<br>$+b_2m_xn_y + b_2m_yn_x$ | MAE<br>2 | $h_x = -a_1n_x + a_2n_y + a_3m_x - a_4m_y$<br>$h_y = a_1n_y + a_2n_x + a_3m_y + a_4m_x$<br>$h_z = a_5m_z$ | $h_x = -a_1n_x + a_2n_y$<br>$h_y = a_1n_y + a_2n_x$<br>$h_z = 0$ |

Although the AHC expression for each spin Laue group is known, the ground-state orientation of the magnetic moments is determined by minimizing the energy $\varepsilon(\boldsymbol{n}, \boldsymbol{m})$ with respect to $\boldsymbol{n}$ and $\boldsymbol{m}$. Consequently, according to our analysis, an altermagnet can develop a finite AHC at specific Néel vector orientations when $\boldsymbol{n}$ is tuned by external means.

*Crystal symmetry design of AHC in altermagnets*—Owing to the scarcity of bulk metallic altermagnets, it remains challenging to identify altermagnets with a large AHC in their magnetic ground state. We therefore systematically analyze CrSb thin films with different orientations, which lower the crystal symmetry of the bulk altermagnet CrSb and thereby enable a tunable anomalous Hall response.

The crystal structures of bulk CrSb and CrSb thin films with three typical cleavage orientations—(0001), ($11\bar{2}0$), and ($1\bar{1}00$)—are shown in Fig. 1. The Néel vector is set along the easy axis (the $c$ axis) of bulk CrSb. **Supplementary Note 4** presents a systematic analysis of the AHC of bulk CrSb and of the CrSb films with the three crystal orientations. The results indicate that the AHC is forbidden in bulk CrSb and in the CrSb ($11\bar{2}0$) film, whereas a finite $\sigma_{xy}$ is allowed in the (0001) and ($1\bar{1}00$) films. Notably, the spin sublattices of the asymmetric CrSb (0001) film cannot be connected by any crystal symmetry operation and should be classified as a ferrimagnet. In contrast, the ($11\bar{2}0$) and ($1\bar{1}00$) films are altermagnets belonging to the ${}^{1}m{}^{-1}m{}^{-1}m$ spin Laue group. Accordingly, the subsequent analysis of the AHC as a function of the Néel vector orientation and SOC strength is restricted to the CrSb ($1\bar{1}00$) film.

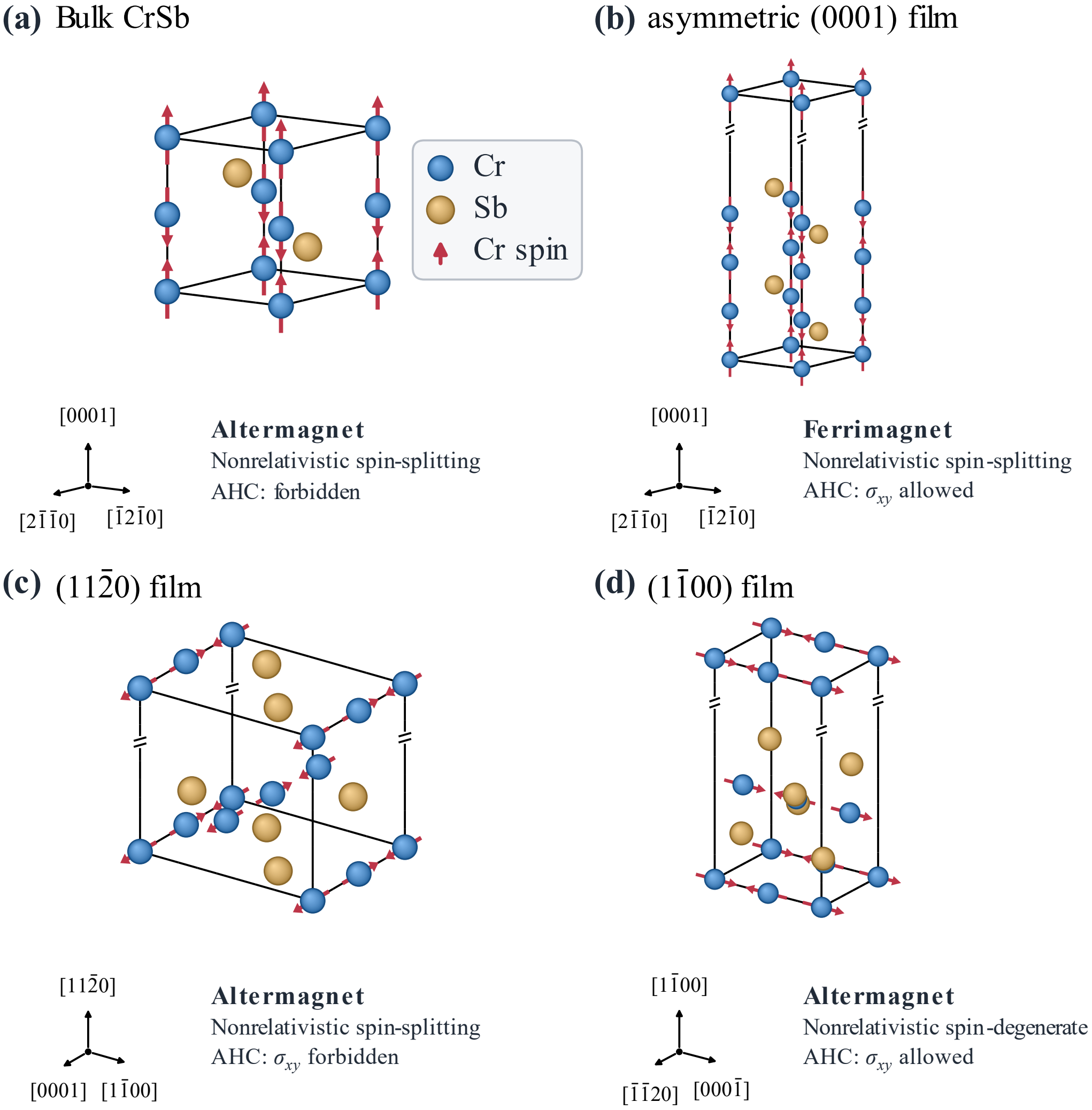

FIG. 1. Crystal structure of (a) bulk CrSb. the CrSb (b) ($0001$), (c) ($11\bar{2}0$) and (d) ($1\bar{1}00$) films, respectively. The lattice basis vectors are annotated with their corresponding crystallographic directions in the bulk, and a 15 Å vacuum slab is inserted along the *z*-axis to suppress interlayer interactions.

Nonrelativistic spin-resolved band structures of bulk CrSb and the CrSb films with different crystal facets are shown in Fig. 2. The asymmetric CrSb (0001) film exhibits spin splitting throughout the entire Brillouin zone, consistent with its ferrimagnetic character. Interestingly, although the CrSb ($1\bar{1}00$) film is constructed from a bulk altermagnet, its band structure remains spin-degenerate across the entire 2D Brillouin zone. This arises because, in 2D altermagnets, the absence of the out-of-plane degree of freedom (taken as the $z$ direction here) leads to spin degeneracy across the 2D Brillouin zone when spin point-group operations $\{T\|C_{2z}\}$ or $\{T\|M_z\}$ are present[32,33]:

$$
\begin{aligned}
&E(k_x,k_y,s)\xrightarrow{\{T\|C_{2z}\}}E(k_x,k_y,-s)\\
&E(k_x,k_y,s)\xrightarrow{\{T\|M_z\}}E(-k_x,-k_y,-s)\xrightarrow{\{C_{2\perp}T\|E\}}E(k_x,k_y,-s)
\end{aligned}
\tag{7}
$$

In contrast, the CrSb $(11\bar{2}0)$ film exhibits nonrelativistic spin splitting but no AHC.

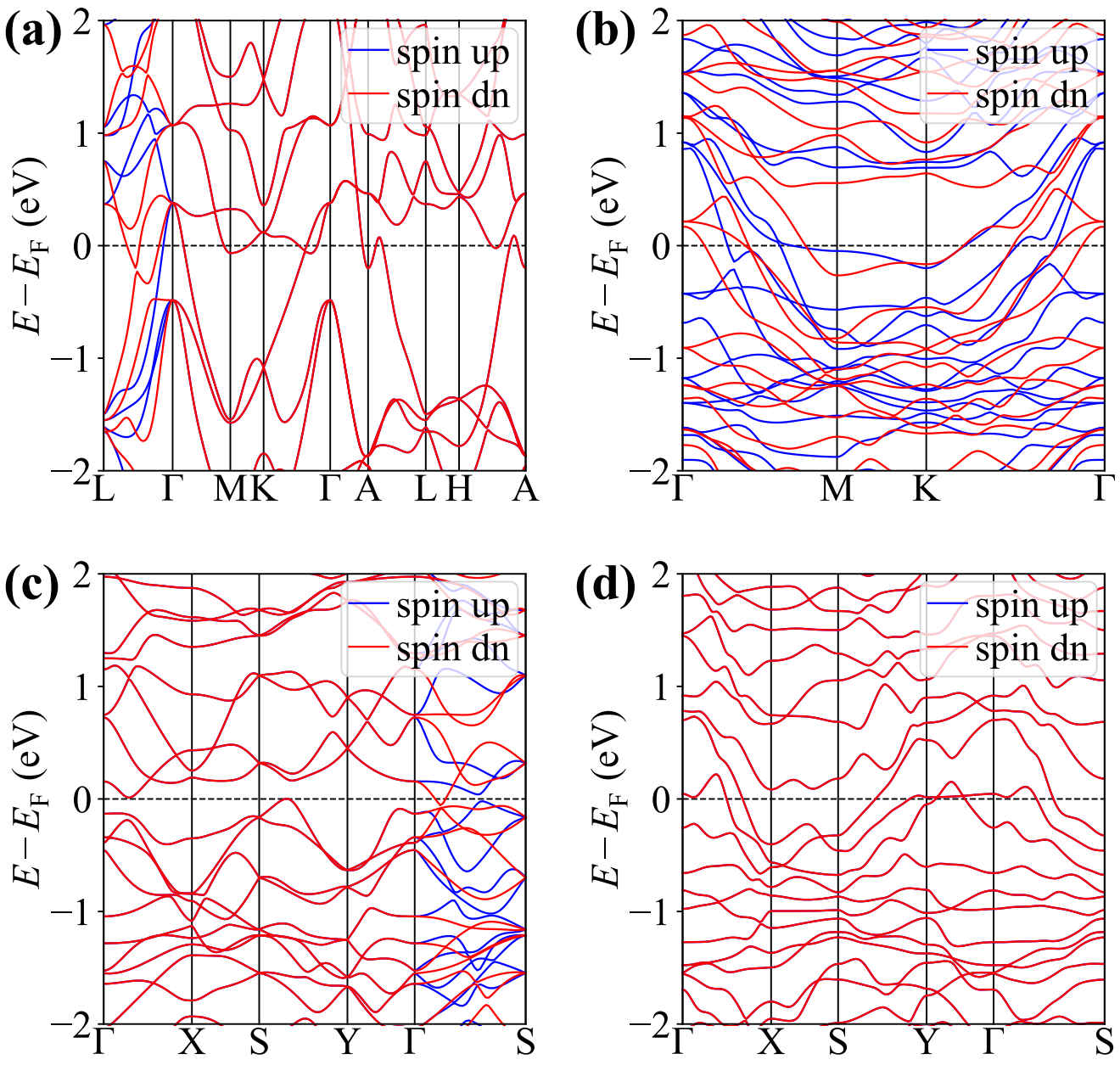

FIG. 2. Nonrelativistic band structure of (a) bulk CrSb (b) CrSb(0001), (c) CrSb$(11\bar{2}0)$ and (d) CrSb$(1\bar{1}00)$ films, respectively. The energy bands of the CrSb $(1\bar{1}00)$ film remain spin-degenerate due to the symmetry operation $\{T\|C_{2z}\}$.

*Intrinsic Hall response and Berry curvature of the nonrelativistic spin-degenerate CrSb thin film*. We next carry out first-principles calculations of the AHC to verify the foregoing theoretical analysis. The details of first-principles calculations are given in **Supplementary Note 5**. The calculated AHC of the CrSb $(1\bar{1}00)$ thin film in the vicinity of the Fermi level is shown in Fig. 3(a). The $\sigma_{xy}$ at the Fermi level lies on a pronounced peak, and reaches a substantial magnitude of 664 S/cm (1.22 $e^2/h$), which is exceptionally large for an antiferromagnet. Comparison of the calculated AHC with other representative antiferromagnetic systems is detailed in **Supplementary Note 6**. To uncover the microscopic origin of this large intrinsic AHC, we map the Berry curvature across the entire Brillouin zone, as displayed in Fig. 3(b). The Berry curvature concentrates at several localized hot spots near the Fermi surface, with the negative contribution from the occupied states outweighing the positive one, giving rise to a prominent net Hall conductivity. The strongest negative curvature, reaching $-791.8\ Å^2$, is located about $0.257Å^{-1}$ from the Γ point along the Γ–Y path. This feature originates from SOC-driven splitting of the originally degenerate bands near the Fermi level, which opens a SOC gap (see Fig. 3(d)) and produces one occupied and three unoccupied bands with strong mutual coupling.

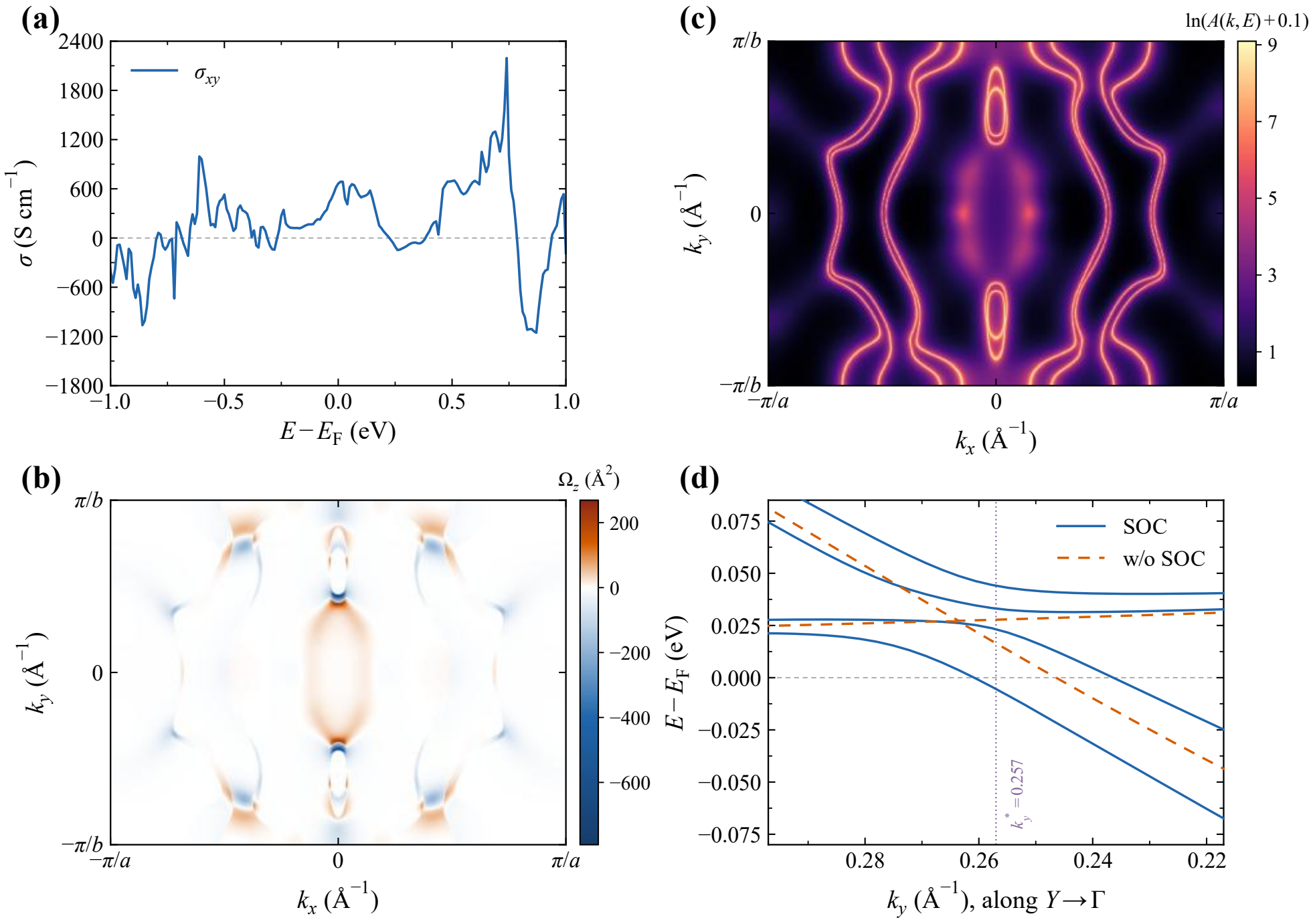

FIG. 3. Intrinsic Hall response of the CrSb $(1\bar{1}00)$ film (a) AHC as a function of energy around the Fermi level. (b) ***k***-resolved Berry curvature in the 2D Brillouin zone. (c) Fermi-surface contours in the Brillouin zone. (d) Energy bands with and without SOC near the negative Berry-curvature hot spot along the Γ–Y line.

*Néel vector angular dependence and SOC scaling of the AHC*—Based on the preceding analysis, the AHC component of the CrSb $(1\bar{1}00)$ film takes the form $\sigma_{xy} \propto n_y$ to the lowest-order approximation. To validate this result, we rotate the Néel vector ***n*** within the $xy$ plane and set the net magnetic moment $\boldsymbol{m}$ to zero to eliminate its contribution. The calculated angular dependence of the AHC is shown in Fig. 4(a), where $\theta$ denotes the angle measured from the $+y$ axis, the linear angular contribution then predicts $\sigma_{xy} \propto \cos\theta$. Similarly, the preceding analysis indicates that the coefficient of $\sigma_{xy}$ with respect to $n_y$ is at least first order in SOC. We therefore vary the SOC strength of the CrSb ($1\bar{1}00$) film. As shown in Fig. 4(b), the AHC exhibits a linear dependence on the SOC strength, confirming that the AHC in the CrSb ($1\bar{1}00$) film originates mainly from a first-order SOC effect.

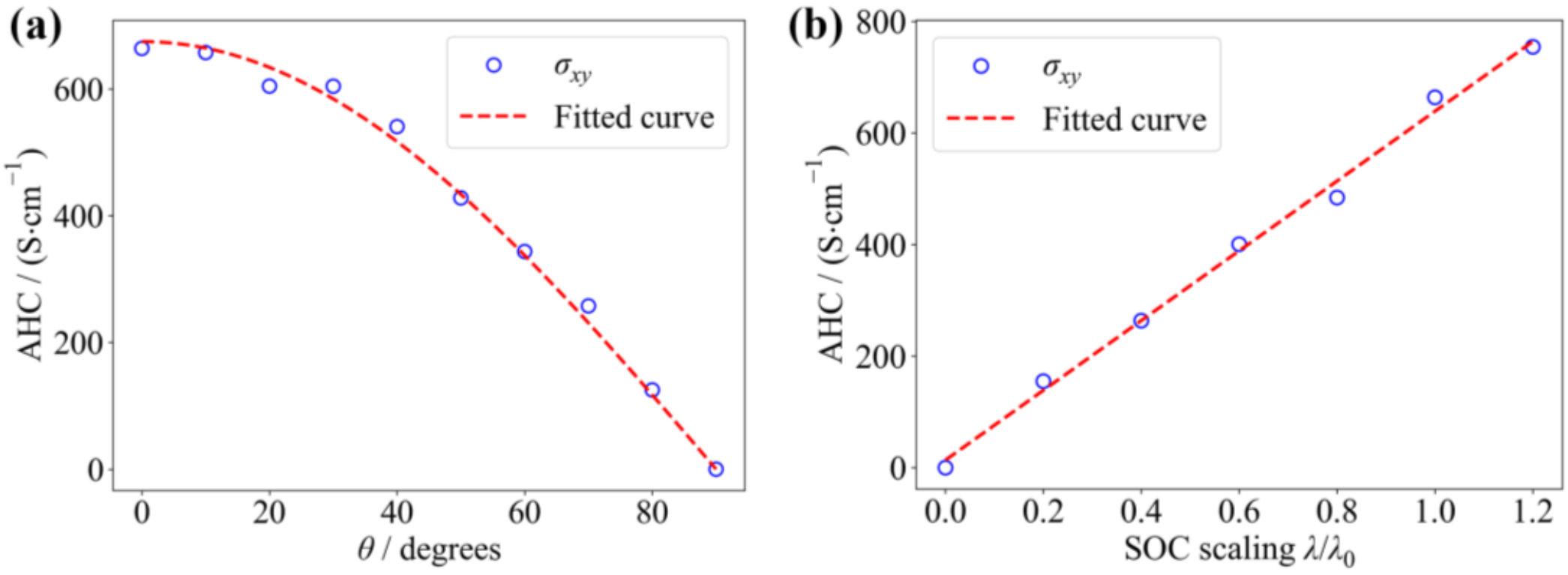

FIG. 4. Néel vector angular and SOC dependence of the AHC in the CrSb ($1\bar{1}00$) film. (a) AHC during in-plane Néel vector rotation, with $\theta$ measured from $+y$ toward $+x$. (b) AHC as the SOC strength is varied for Néel vector along $+y$ direction. The near-linear trend supports a dominant first-order SOC contribution.

We also calculated the thickness dependence of the AHCs in the CrSb ($1\bar{1}00$) film. The results show that even when the film thickness is increased fourfold (i.e., the unit cell contains 16 Cr and 16 Sb atoms, approximately 2.9 nm), the AHC retains a high value of 107 S/cm, as detailed in **Supplementary Note 7**. And the AHC of the ferrimagnetic CrSb (0001) film is provided in **Supplementary Note 8**.

*Conclusion*—We systematically investigate the origin of the AHE in altermagnets, establishing the quantitative dependence of the AHC on both the antiferromagnetic order parameters and the SOC strength. By using group representation theory, we expand the AHC as a function of the Néel vector $\boldsymbol{n}$ and the SOC induced net magnetic moment $\boldsymbol{m}$ for the 10 altermagnetic spin Laue groups, demonstrate that the AHE in altermagnetic systems is governed primarily by the Néel vector $\boldsymbol{n}$— in sharp contrast to magnetic materials with nonrelativistic net magnetic moment.

By crystal-symmetry engineering, the CrSb ($1\bar{1}00$) film is nonrelativistic spin-degenerate but supports a sizable AHC. The first-principles results are in excellent agreement with our theoretical predictions. Remarkably, the CrSb ($1\bar{1}00$) film yields an AHC approximately hundreds of S/cm, an exceptionally large value for AFMs, and displays a cosine angular dependence together with approximately linear SOC scaling over the calculated range. Our findings offer perspectives on altermagnet material and crystal symmetry engineering with large Hall response and for low-power antiferromagnetic spintronics applications.

*Acknowledgments*—This work was supported by the National Natural Science Foundation of China (Grants No. T2394475, No. T2394470), and the National Key Research and Development Program of China (2024YFA1611200).